\documentclass{aa} % for the letters 
\usepackage{graphicx}
\usepackage{xcolor}
\usepackage{float}
\usepackage{chngcntr}
\usepackage{textcomp}
\usepackage{booktabs}
\usepackage{comment}
\usepackage{multirow}
\usepackage{stfloats}

\usepackage{siunitx}
\usepackage[colorlinks]{hyperref}  
\hypersetup{citecolor=blue} 

\usepackage{txfonts}
\begin{document}

   \title{Making a case for Case B: Dissecting the long-period \\ WR + Be binary WR~143 with HERMES and \textbf{\textit{Gaia}}}

   \subtitle{}

    \author{N. Van den put\inst{\ref{inst:kul}} 
            \and
            D.\ Pauli\inst{\ref{inst:kul}}
            \and
            K.\ Deshmukh\inst{\ref{inst:kul},\ref{inst:lgi}}%\thanks{Corresponding author; %\texttt{astro.kunal.deshmukh@gmail.com}}
            \and
            H.\ Sana\inst{\ref{inst:kul},\ref{inst:lgi}}
            \and
            K.\ Dsilva\inst{\ref{inst:ulb},\ref{inst:blu}}
            \and
            T.\ Shenar\inst{\ref{inst:TelAv}}
           }

   \institute{
   {Leuven Centre for Astrophysics, Institute of Astronomy, KU Leuven, Celestijnenlaan 200D bus 2401, 3001 Leuven, Belgium\label{inst:kul}}
   %\email{astro.kunal.deshmukh@gmail.com}
   \and %LeuveGravityInstitute
    {Leuven Gravity Institute, KU Leuven, Celestijnenlaan 200D, box 2415, 3001 Leuven, Belgium \label{inst:lgi}}
    \and
    {Institut d’Astronomie et d’Astrophysique, Universit\'e Libre de Bruxelles CP 226, Avenue Franklin Roosevelt 50, 1050 Brussels, Belgium \label{inst:ulb}}
    \and
    {Brussels Laboratory of the Universe (BLU-ULB), Universit\'e libre de Bruxelles, Brussels, Belgium \label{inst:blu}}
    \and
    {The School of Physics and Astronomy, Tel Aviv University, Tel Aviv 6997801, Israel\label{inst:TelAv}}
    }

   \date{Received; Accepted}

  \abstract
  {Long-period Wolf-Rayet binaries can serve as benchmark systems to calibrate Case B mass transfer in massive binary stars. While binary evolution models predict a considerable population descending from such a mass transfer phase, observed systems supporting it remain scarce.}
  {We aim to constrain the orbital parameters of WR~143, a newly identified long-period WR + Be binary, based on spectroscopic observations from the Mercator telescope and astrometric measurements from {\it Gaia} Data Release 4. We also investigate whether a past episode of Case~B mass transfer can account for the present-day orbital and stellar parameters of the system.}
  {We analyzed high-resolution optical spectra obtained with the HERMES spectrograph on the Mercator telescope. We derived radial velocities (RVs) for the binary components and combined them with the astrometric observations to constrain the orbital parameters of the system. We also fitted stellar atmosphere models to the observed spectrum to determine the stellar parameters, including mass estimates, of both components. Finally, we compared stellar parameters with detailed single and binary stellar evolution models to test possible formation scenarios.}
  {Following the orbit fitting analysis, we determine dynamical masses for the binary components $M_{\rm WR} = 8.8^{+2.0}_{-2.1}\,M_\odot$ and $M_{\rm Be} = 8.4^{+1.4}_{-1.6}\,M_\odot$. We report individual luminosities of $\log(L_\mathrm{WC}/L_\odot)=5.3\pm0.2$ and $\log(L_\mathrm{Be}/L_\odot)=4.1\pm0.2$ for the WC and Be components, respectively. Based on a best-fit orbital period of 887 days, eccentricity of 0.25, and the rapid rotation of the Be component, we find the binary formation channel most plausible for WR~143.}
  {We report a detailed orbital and atmospheric analysis of WR~143 and propose it as a candidate post-Case-B massive binary. It highlights the occurrence of post-interaction systems that retain non-zero eccentricities, and will serve as a key system to calibrate eccentric mass transfer in massive binaries.} 


   \titlerunning{The WR + Be binary WR~143 as a product of Case B mass transfer}
   
   \maketitle
%
%-------------------------------------------------------------------

\section{Introduction}

Classical Wolf-Rayet (WR) stars are the evolved remnants of massive stars that have lost a significant fraction of their hydrogen-rich envelopes \citep{1987Maeder,1987Langer}. They are burning helium or heavier elements in their core and drive strong, optically thick stellar winds \citep{2007Crowther,2026Shenar}. The formation of WR stars is attributed to two main channels: the Conti scenario, where the progenitor strips its own envelope via stellar winds \citep{1975Conti}; and binary-stripping, where the progenitor is stripped via mass transfer to a companion star \citep{1967Paczynski}. 

Detailed binary evolution models accounting for both formation channels predict WR binaries to exist at a wide range of orbital periods from $P\approx\SIrange{1}{10000}{d}$ \citep{2020Langer,2022Pauli,2026Briel}. However, the observed population predominantly consists of short-period binaries ($P\lesssim100$\,d) formed via Case~A mass transfer, partly owing to the reduced sensitivity of spectroscopic observations at longer periods \citep{2023Dsilva}. An interferometric survey of 39 Galactic WRs by \citet{2024Deshmukh} hinted at a lack of long-period WR binaries, which are expected from Case~B mass transfer. A recent study by \citet{2026WRGaia} analyzed {\it Gaia} astrometric data for 276 Galactic WRs and cemented this lack further. The emerging observational evidence is thus not consistent with the predicted orbital period distribution of WR binaries, and calls for a closer look at the mass transfer assumptions traditionally used in binary evolution models.

While short-period WR binaries have been subject to detailed observational and theoretical analyses to calibrate binary evolution models \citep[e.g.,][]{2018Vanbeveren,2025Nuijten}, only a handful of long-period binaries exist to enable studies of binary interaction physics at the extremes \citep[e.g.,][]{2024Richardson,2024Holdsworth}. 
WR~143 ({\it Gaia}~DR3~2064136925704910080) is a Galactic WC4 + Be binary system located in the constellation Cygnus. \citet{1968Smith} first suggested the presence of an OB companion based on unusually weak WR emission lines, which were interpreted to be the result of continuum dilution. They suspected it to be a WC5 + OB binary system. \citet{1990Smith} later reclassified the WR star as WC4 based on the relative strengths of its optical C and O emission lines. More than a decade later, \citet{2006Varricatt} provided the first evidence for a Be binary companion. They detected narrow H\,{\sc i} and He\,{\sc i} emission lines in the near-infrared spectrum, as well as H$_\alpha$ emission on top of the He\,{\sc ii}-C\,{\sc ii} blend of the WR. The binary nature of WR~143 was further supported by \citet{2020Dsilva}, who reported a peak-to-peak radial velocity (RV) variation of 11.2 km\,s$^{-1}$ with a scatter of 4.2 km\,s$^{-1}$ based on six high-resolution spectroscopic observations taken over three months. This variation was sufficient to cross their threshold for binary detection and classify WR~143 as a binary, although no orbital solution was known for the system. 

Recently, WR~143 was one of only three long-period WR binaries published in the Non-Single Star (NSS) catalog of the {\it Gaia} Data Release 4 (DR4, \citealt{Arenou2026}). The NSS orbital period of $P=888$ days, modest eccentricity of $e=0.22$, and the likely rapid rotation of the companion inferred from its Be nature suggest a possible binary-interaction origin for the binary. WR~137 is so far the only well-studied WR binary with a rapidly rotating Oe companion \citep{2024Richardson}. While it has a similar eccentricity, its much longer period of 4786 days makes a previous Case~B mass transfer phase unlikely. In this regard, the orbital properties of WR~143 are closer to the model predictions for post-Case-B binaries \citep{2020Langer,2026Briel}, prompting a detailed analysis to test possible formation channels for long period WR system.

In this study, we leverage spectroscopic observations from the Mercator telescope and the astrometric measurements from DR4 to constrain the orbital parameters of WR~143, the stellar parameters of the binary components, and the formation of the system. In Sect.\,\ref{sec:obs}, we describe the observations, followed by RV measurements and orbit fitting in Sect.\,\ref{sec:rv}. Section\,\ref{sec:specfit} describes the spectroscopic analysis to determine stellar parameters, followed by discussion on the possible formation scenarios in Sect.\,\ref{sec:dis} and conclusion in Sect.\,\ref{sec:conclusion}.

\section{Observations and data reduction}
\label{sec:obs}

\subsection{Spectroscopy} \label{sec:spectroscopy}

We use 30 epochs of high-resolution ($\lambda/\Delta\lambda\approx85\,000$) spectroscopic observations of WR~143 retrieved from the HERMES Archive \citep{2026Winckel}. The spectra were obtained between 2018 and 2024 with the HERMES spectrograph at the Mercator Telescope \citep{2011Raskin} and span a wavelength range of approximately 3765\,\si{\angstrom}\,--\,9005\,\si{\angstrom}. The data were reduced using the HERMES data reduction pipeline. We normalize all spectra following the method described in \citet{2012Fahed} and \citet{2017Desforges}. In summary, first a mean reference spectrum was constructed from the 50\% highest signal-to-noise ratio (S/N) spectra. Each spectrum was then divided by this reference, and the resulting ratio was fitted with a 5th-degree Legendre polynomial. Next, each individual observed spectrum was divided by its corresponding fit, so that all spectra are put at the same level. Following that, the mean of the leveled spectra was fitted with a cubic spline through pseudo-continuum regions. Finally, each leveled spectrum was divided by this fit to get the normalized spectra. All observation times are converted to Barycentric Julian Dates (BJDs), and a summary is provided in Table\,\ref{tab:wr143_rvs}.

\subsection{Photometry} 

To construct the spectral energy distribution (SED) for a detailed stellar atmosphere fitting (see Sect.~\ref{sec:specfit}), we employ archival photometry spanning the near-ultraviolet to the mid-infrared. The photometric measurements and corresponding references are listed in Table~\ref{tab:photometry}. 

\begin{table}
\small
\caption{Photometric measurements adopted for WR\,143.}
\label{tab:photometry}
\centering
\begin{tabular}{lcl}
\hline\hline
Filter & Magnitude & Reference \\
\hline
2MASS $J$   & 8.585 & \citet{2003Curti}\\
2MASS $H$   & 8.086 & \citet{2003Curti} \\
2MASS $K_{\rm s}$ & 7.531 & \citet{2003Curti} \\
Johnson $U$ & 13.42& \citet{2002Ducati}\\
Johnson $B$ & 12.67 & \citet{2002Ducati} \\
Johnson $V$ & 11.46 & \citet{2002Ducati} \\
{\it Gaia} $G$    & 10.797 & \citet{2022Gaia} \\
Cousins $R$ & 10.499 & \citet{2023Montegriffo} \\
Cousins $I$ & 9.721 & \citet{2023Montegriffo} \\
SDSS $u$    & 14.395 & \citet{2023Montegriffo} \\
SDSS $g$    & 12.229 & \citet{2023Montegriffo} \\
SDSS $r$    & 10.756 & \citet{2023Montegriffo} \\
SDSS $i$    & 9.809 & \citet{2023Montegriffo} \\
WISE W1     & 6.468 & \citet{2014Cutri}\\
WISE W2     & 6.011 & \citet{2014Cutri} \\
WISE W3     & 5.521 & \citet{2014Cutri} \\
WISE W4     & 4.818 & \citet{2014Cutri} \\
\hline
\end{tabular}
\end{table}

\subsection{Epoch astrometry}

We retrieve epoch astrometry data for WR 143 from {\it Gaia} DR4 \citep[for more details, see][]{2026Hernandez}. The data consist of 1040 one-dimensional
along-scan CCD positions from 104 field-of-view transits. They span 1895\,d, from 2014 November to 2020 January. Each observation gives the along-scan centroid position, its formal uncertainty, the scan position angle, and the parallax factor. We used the 848 CCD observations accepted by the astrometric global iterative solution (AGIS), which fall in 96 transits of 8--9 CCDs each. None of these transits is flagged as blended or multi-peaked.

Additionally, we retrieve the DR4 astrometric parameters including orbital parameters published in the NSS catalog \citep{Arenou2026}. A summary of key parameters is provided in Table\,\ref{tab:wr143_nss}.

\begin{table}[H]
\centering
\caption{\textit{Gaia} DR4 non-single-star (NSS) orbital solution for WR\,143.}
\label{tab:wr143_nss}
\begin{tabular}{lc}
\hline\hline
Parameter & Value \\
\hline
%$\varpi$ [mas] & $0.493 \pm 0.018$ \\
$P$ [d] & $888.5 \pm 6.2$ \\
$T_{\rm peri}$ [BJD]\tablefootmark{a} & $2457521 \pm 33$ \\
$e$ & $0.22 \pm 0.05$ \\
$i$ [deg] & $132.3 \pm 2.8$ \\
$\omega$ [deg]\tablefootmark{b} & $132 \pm 13$ \\
$\Omega$ [deg]\tablefootmark{b} & $148.0 \pm 4.0$ \\
$a_0$ [mas] & $0.703 \pm 0.024$ \\
\hline
\end{tabular}
\tablefoot{
\tablefoottext{a}{Converted from the \textit{Gaia} value ($-415.4 \pm 32.9$\,d), which is given relative to the DR4 reference epoch J2017.5 (BJD 2457936.875).} \tablefoottext{b}{Degenerate with $\omega$+180 and $\Omega$+180.}
}
\end{table}

\section{Analysis of the binary orbit}
\label{sec:rv}

\subsection{Radial velocities of the WR component} \label{subsec:rv}

We measured the RVs of the WR component using the 1D cross-correlation method described in \citet{2003Zucker} and \citet{2019Shenar}\footnote{\url{https://github.com/TomerShenar/Cross-correlation}}. For each epoch, the cross-correlation function (CCF) was constructed by shifting a reference spectrum across a velocity range of $-400$ to $+400$ km\,s$^{-1}$. Initially, the highest-S/N observation, highlighted in bold in Table\,\ref{tab:wr143_rvs}, was adopted as the reference template. The RVs were obtained by fitting a parabola to the established CCF. The corresponding uncertainties were estimated from the curvature of the CCF peak, following \citet{2003Zucker}. Using the preliminary RV measurements, the spectra were shifted to the reference frame and co-added to construct a higher-S/N template. The cross-correlation procedure was then repeated using this co-added spectrum as the reference template to get the final RVs.

We performed the cross-correlation over the wavelength range $\SIrange{4400}{6840}{\angstrom}$. Shorter wavelengths were excluded from the fitting procedure due to their low S/N and longer wavelengths were excluded due to the telluric bands contaminating the spectral lines. Within the fitting range, we masked regions containing spectral lines that we associate with the Be companion (He\,{\sc i} $\lambda4471$, H$_\beta$, He\,{\sc i} $\lambda4922$, and H$_\alpha$), the interstellar Na\,{\sc i} D doublet ($\lambda\lambda5890,5896$), the telluric O$_2$ band around 6300 \si{\angstrom}, and other small regions affected by telluric absorption. The resulting RVs have a typical CCF uncertainty of 0.3 km\,s$^{-1}$ and exhibit a peak-to-peak variability of 48.7 km\,s$^{-1}$.

\begin{figure}
    \centering
    \includegraphics[width=\columnwidth]{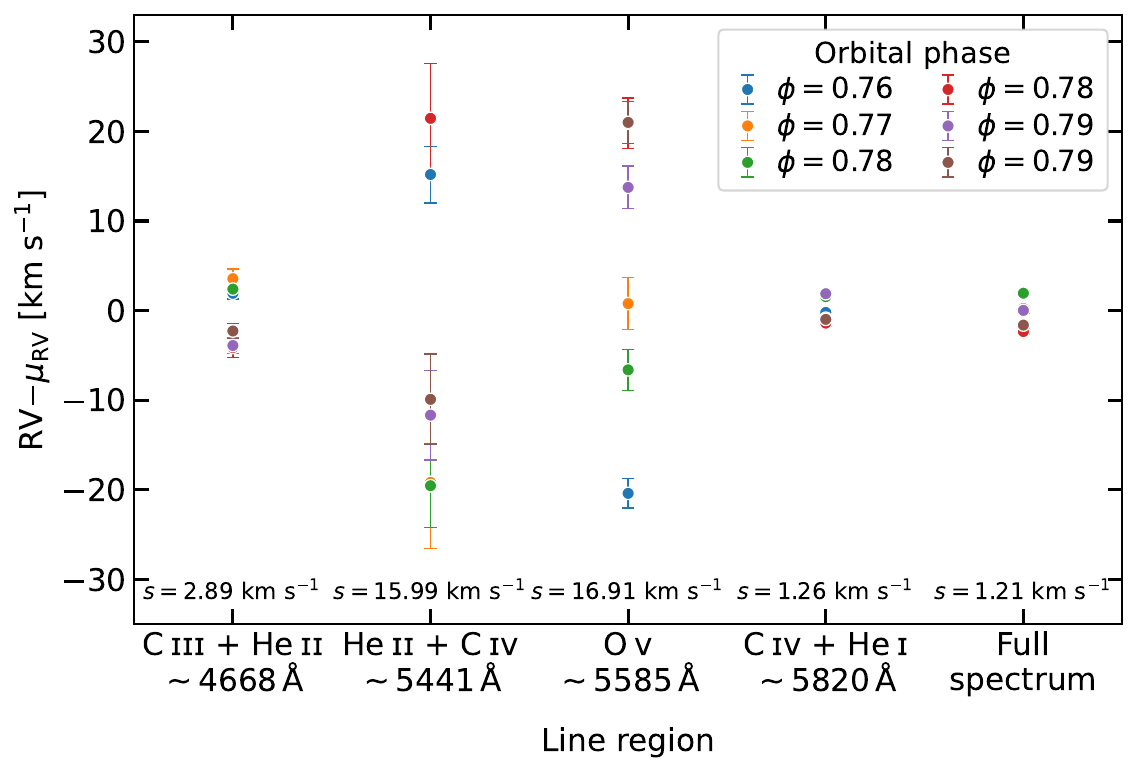}
    \caption{Comparison of the RV scatter of the four selected line regions, and the full spectrum ($\SIrange{4400}{6840}{\angstrom}$) as defined in the text. Different colors indicate different observations with their orbital phase mentioned. For each line region, weighted standard deviation $s$ is shown at the bottom. The full spectrum yields the lowest scatter.}
    \label{fig:rv_scatter}
\end{figure}

Most WR stars exhibit variable emission-line profiles, which can have an impact on the measured RVs \citep{2020Dsilva}. To investigate the contribution of line variability on the RV precision, we measured the individual Doppler shift of this set of lines through the same cross-correlation method: C\,{\sc iii} $\lambda4650$ + He\,{\sc ii} $\lambda4686$, He\,{\sc ii} $\lambda5411$ + C\,{\sc iv} $\lambda5471$, O\,{\sc v} $\lambda\lambda5572$--$5598$, C\,{\sc iv} $\lambda\lambda5801,5812$ + He\,{\sc i} $\lambda5876$, and the full spectrum as defined earlier. To minimize the contribution of orbital RV variations to our results, we select a set of 6 spectra taken in a narrow orbital phase interval ($\phi=0.76-0.79$), similar to the analysis from \citet{2020Dsilva}. For each of these lines, we subtracted their weighted mean RV and calculated their weighted standard deviation $s$, which represents the RV scatter. The mean-subtracted RVs and corresponding $s$ are displayed in Fig.~\ref{fig:rv_scatter} for each line. They indicate that the most stable diagnostics are obtained from the stronger C\,{\sc iii} $\lambda4650$ + He\,{\sc ii} $\lambda4686$ and C\,{\sc iv} $\lambda\lambda5801,5812$ + He\,{\sc i} $\lambda5876$ blended lines. In contrast, the weaker He\,{\sc ii} $\lambda5411$ + C\,{\sc iv} $\lambda5471$ and O\,{\sc v} $\lambda\lambda5572$--$5598$ lines show a much larger scatter. Overall, cross-correlation over the full spectrum yields the lowest scatter, thus most stable RVs, and we proceed with it in the rest of the paper. This comparison was performed solely to assess the stability of the different RV diagnostics and to select the optimal wavelength region for cross-correlation. The measured scatter was therefore not included as an additional contribution to the RV uncertainties.

In addition to the RV uncertainty derived from the CCF, we estimated a systematic uncertainty arising from the choice of normalization. To quantify this, we repeated the RV measurements using different spectral normalization methods. First, we applied the method described in Sect.~\ref{sec:spectroscopy}, and varied the degree of the Legendre polynomials (4, 5 and 6, respectively). We also explored an alternative normalization approach similar to \citet{2024Royer}, in which Chebyshev polynomials of degrees 6, 7 and 8 were fitted to selected pseudo-continuum regions. For each epoch, we calculated the standard deviation of the RVs obtained from these six normalization choices. The normalization uncertainty $\sigma_{\rm norm}$ was then estimated as the median of the standard deviations over all epochs. This resulted in $\sigma_{\rm norm} = 1.53$ km\,s$^{-1}$. For the final RV measurements, we adopted the normalization method described in Sect.~\ref{sec:spectroscopy}. Assuming independent uncertainties, the total RV uncertainty of each epoch was calculated as $\sigma_{\rm RV} = \sqrt{\sigma_{\rm CCF}^2 + \sigma_{\rm norm}^2}$, where $\sigma_{\rm CCF}$ is its individual CCF uncertainty and $\sigma_{\rm norm} = 1.53$ km\,s$^{-1}$. Other systematic effects such as wind-induced RV variability are not explicitly included in these uncertainties, and are instead accounted for by including a jitter term when fitting the orbit (see Sect.\,\ref{sec:orbit}).

\subsection{Radial velocities of the Be component}
\label{sec:be}

The spectral lines of the Be companion are too weak to yield reliable RVs through cross-correlation. We therefore derive its RVs by fitting individual line profiles and determining the Doppler shifts of the fitted line centers. We identified signatures of the Be companion in four Balmer lines (H$_\alpha$, H$_\beta$, H$_\gamma$, and H$_\delta$) and two He\,{\sc i} lines ($\lambda4471$ and $\lambda4922$). However, not all of these lines are suitable for RV measurements. H$_\delta$ and He\,{\sc i} $\lambda4471$ are too weak and lie in low-S/N regions, while H$_\alpha$ occasionally appears in emission, likely originating from the Be star's decretion disc. Figure\,\ref{fig:halpha} in App.\,\ref{app:halpha} shows the variability in H$_\alpha$ for reference. As a result, we adopted the more prominent absorption lines H$_\gamma$, H$_\beta$, He\,{\sc i} $\lambda4922$, supplemented by H$_\alpha$ when observed in absorption. Since these lines are weak with respect to the continuum, spectra obtained within 30 days were co-added to improve the S/N. This interval corresponds to approximately 3\% of the orbital period, and we account for the temporal coverage of each co-added spectrum by including an uncertainty on the phase.

\begin{figure*}[t]
    \centering
    \includegraphics[width=\textwidth]{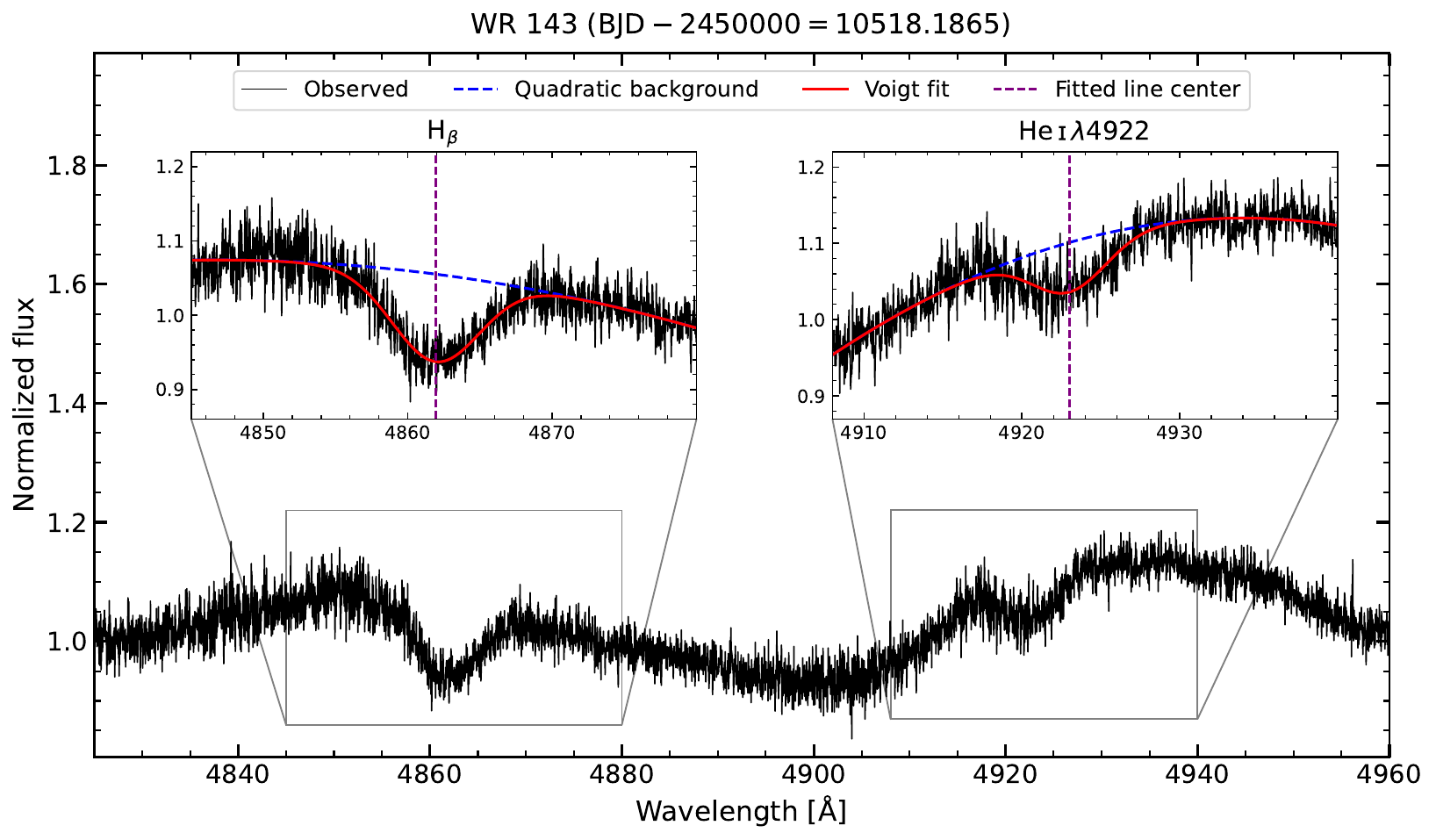}
    \caption{Spectrum of the last observation zoomed in on the H$_\beta$ and He\,{\sc i}\,~$\lambda4922$ line region. For each zoomed inset, the quadratic background is shown in blue, while the Voigt fit is indicated in red and the fitted line center is shown in purple.}
    \label{fig:fit_be}
\end{figure*}

For each line, the continuum in a selected interval around it was approximated by a quadratic polynomial fit, including the contribution of the WR component. This polynomial was subsequently held fixed while a Voigt absorption profile was fitted to the Be line. An example is shown in Fig~\ref{fig:fit_be} for H$_\beta$ of the last observation. For each line, the fitted line center was converted to an RV using the classical Doppler formula, while its uncertainty was determined from the covariance matrix of the Voigt-profile fit. We excluded fits where the absorption line was not well pronounced and the Voigt profile started fitting noise instead, thus resulting in unreliable RV measurements. For each epoch, the final RV of the Be companion was determined by taking the mean of the RVs derived from the individual absorption lines. The resulting RVs and their corresponding uncertainties are listed in Table\,\ref{tab:wr143_rvs}. The derived Be RVs are sensitive to systematic effects associated with the choice of polynomial degree, fitting range, etc. To assess the influence of the polynomial degree, we repeated the fits using polynomials of degrees 2, 3, and 4. For each epoch, we calculated the standard deviation of the RVs obtained with these different polynomial degrees. The median of these standard deviations across all epochs yielded a typical systematic RV scatter of $4.3$ km\,s$^{-1}$. Given their sensitivity to the adopted fitting model and other systematic effects, the derived Be RVs should be interpreted with caution. Also, the quoted uncertainties do not explicitly account for the systematic effects and may therefore underestimate the true RV uncertainties. However, the systematic uncertainties may contribute to the jitter term included in the SB2 fit (see Sect.~\ref{sec:orbit}).

\subsection{Orbit fitting}
\label{sec:orbit}

We fitted the \textit{Gaia} epoch astrometry jointly with the RVs as a single Keplerian orbit using the COMbined Binary Orbit FItting Tool (\texttt{combofit}\footnote{\url{https://github.com/hsana/combofit}}). The astrometric model was fitted to the 848 AGIS-accepted CCD positions directly, without a color term. An astrometric jitter $\sigma_{\mathrm{AL}}$ was added in quadrature to the formal uncertainty of each CCD observation, to absorb scatter beyond the formal errors. The orbit was parametrized by:
the period $P$;
the eccentricity $e$;
the argument of periastron of the WR star $\omega_{\mathrm{WR}}$;
the longitude of the ascending node $\Omega$;
the inclination $i$;
the mean anomaly $M_0$ at the reference epoch J2017.5;
the masses $M_{\mathrm{WR}}$ and $M_{\mathrm{Be}}$;
the parallax $\varpi$;
and the fraction $\beta_G$ of the $G$-band flux contributed by the Be star. The photocenter orbit has semi-major axis $a_0 = |B - \beta_G|\,a$, where $a$ is the relative orbit in angular units and $B = M_{\mathrm{Be}}/M_{\mathrm{tot}}$. It enters the along-scan model through the Thiele-Innes constants. The RV semi-amplitudes follow from the same elements. The astrometry and the RVs therefore constrain one common set of parameters. For each RV data set we added a jitter term $\sigma_{\mathrm{RV}}$ in quadrature to the formal uncertainties. It absorbs scatter beyond the measurement errors, such as wind variability of the WR star and line-profile variability of the Be star.

Parameters that enter the model linearly were marginalized analytically in the likelihood. These are the positional offsets, the proper motion, the parallax zero point, and a separate systemic velocity $\gamma$ for each RV data set, which absorbs the zero point of its template. They were then redrawn from their conditional posteriors for each posterior sample. We sampled the posterior with the nested-sampling
algorithm \citep{2004Skilling} as implemented in \texttt{dynesty} \citep{2020Speagle}.
We performed two fits:
\begin{itemize}
\item In the SB1 fit, the astrometry is combined with the 30 RVs of the WR star. We used 1000 live points, random-walk sampling and multi-ellipsoid bounds. The priors are uniform in $\varpi$, $P$, $M_0$, $e$, $\omega_{\mathrm{WR}}$ and $\Omega$, uniform in both masses over 1--40\,$M_\odot$ and in $\beta_G$ over 0--0.5, isotropic in $i$, and log-uniform in both jitters.
\item In the SB2 fit, the astrometry is combined with the WR and Be-star RVs from the 30-day bins described in Sect.\,\ref{sec:be}, both components with their own $\gamma$ and $\sigma_{\mathrm{RV}}$. The binned WR RVs are measured in a similar manner as the single-epoch RVs. We used 2500 live points for this fit.
\end{itemize}

\begin{figure*}[thb]
    \centering
    \includegraphics[width=\textwidth]{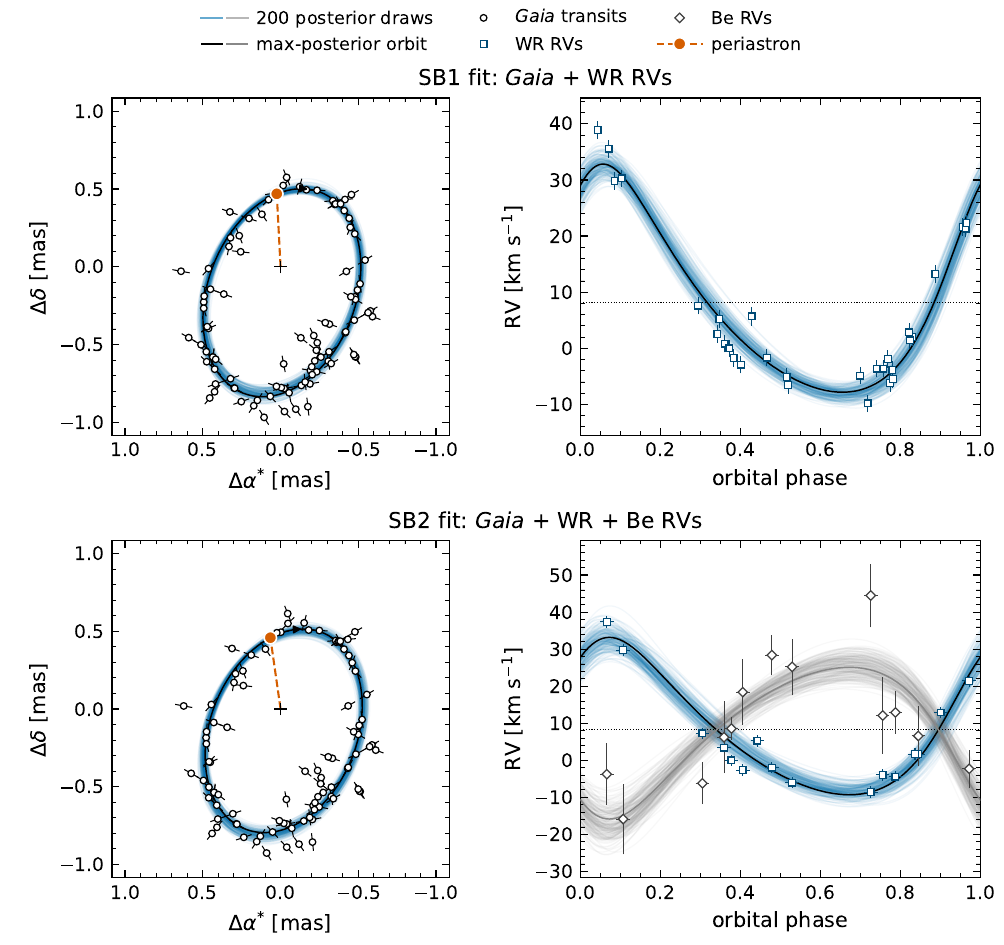}
    \caption{Joint astrometric and spectroscopic orbit of WR\,143. \textit{Top:} SB1 fit (\textit{Gaia} astrometry and WR RVs). \textit{Bottom:} SB2 fit (\textit{Gaia} astrometry and WR and Be-star RVs). \textit{Left:} photocenter orbit on the sky relative to the barycenter (plus sign). For display, the CCD positions of each \textit{Gaia} transit are averaged with inverse-variance weights, with the fitted astrometric jitter added to each CCD uncertainty. Each transit mean is plotted at the model position for its epoch, displaced along the scan direction by its residual and shown with corresponding error bars. The arrow shows the direction of motion, and the dashed line marks the line of apsides from the barycenter to periastron. \textit{Right:} RVs folded on the period and periastron time of the maximum-posterior orbit, with phase zero at periastron. The Be-star RVs are shifted onto the systemic velocity of the WR data set (dotted line). Error bars are the formal uncertainties, without the fitted RV jitter. In all panels, the solid curves show the maximum-posterior orbit and the faint curves 200 random posterior draws.}
    \label{fig:orbit}
\end{figure*}

We quote posterior modes and 68\% highest-density intervals, with derived quantities computed for each posterior sample.
Both fits converge on the same orbit, with all parameters listed in Table\,\ref{tab:orbital_parameters}, and both fits shown in Fig.\,\ref{fig:orbit}. For a cleaner illustration, Fig.~\ref{fig:orbit} shows the inverse-variance mean of each transit in the epoch astrometric data, rather than all individual CCD observations. Both sets of orbital parameter results are also consistent with the NSS solution (Table\,\ref{tab:wr143_nss}).

In the SB1 fit, the WR RVs fix the size of the WR orbit, and the astrometry fixes $a_0 = |B - \beta_G|\,a$, but together they do not determine $B$ and $\beta_G$ separately. The individual masses, the mass ratio, $a$ and $\beta_G$ are therefore are not constrained in this case. The Be-star RVs supply $K_{\mathrm{Be}}$ and break this degeneracy. The SB2 fit gives $q = M_{\mathrm{Be}}/M_{\mathrm{WR}} = 0.95^{+0.15}_{-0.14}$, $M_{\mathrm{WR}} = 8.8^{+2.0}_{-2.1}\,M_\odot$, $M_{\mathrm{Be}} = 8.4^{+1.4}_{-1.6}\,M_\odot$, $a = 4.77^{+0.22}_{-0.37}$\,au, and $\beta_G = 0.204^{+0.039}_{-0.034}$. The masses are measured only based on Kepler's laws, without assumptions about the light ratio or the stellar types.

\begin{table}
\caption{Orbital and physical parameters of WR\,143 from joint nested-sampling fits of the \textit{Gaia} DR4 epoch astrometry and the RVs.}
\label{tab:orbital_parameters}
\centering
\renewcommand{\arraystretch}{1.25}   % room for the asymmetric uncertainties
\begin{tabular}{lcc}
\hline\hline
Parameter & SB1 fit & SB2 fit \\
 & (\textit{Gaia} + WR) & (\textit{Gaia} + WR + Be) \\
\hline
\multicolumn{3}{l}{\textit{Orbital elements}} \\
$P$ [d]                                  & $885.8^{+2.4}_{-2.0}$       & $886.9^{+2.9}_{-2.5}$ \\
$e$                                      & $0.258^{+0.022}_{-0.024}$   & $0.253^{+0.022}_{-0.028}$ \\
$\omega_{\mathrm{WR}}$ [deg]             & $324.7^{+3.8}_{-6.2}$       & $318.9^{+6.0}_{-5.8}$ \\
$\Omega$ [deg]                           & $336.6^{+1.4}_{-2.1}$       & $335.4^{+1.9}_{-2.2}$ \\
$i$ [deg]                                & $134.2^{+1.8}_{-1.3}$       & $134.3^{+1.8}_{-1.3}$ \\
$T_{\mathrm{peri}}$ [BJD]\tablefootmark{a} & $2458420^{+9}_{-14}$     & $2458408^{+16}_{-12}$ \\
\hline
\multicolumn{3}{l}{\textit{Radial velocities}} \\
$K_{\mathrm{WR}}$ [km\,s$^{-1}$]         & $20.56^{+0.87}_{-0.91}$     & $20.7 \pm 1.5$ \\
$K_{\mathrm{Be}}$ [km\,s$^{-1}$]         & -- & $21.4^{+2.6}_{-2.5}$ \\
$\gamma_{\mathrm{WR}}$ [km\,s$^{-1}$]\tablefootmark{b} & $8.14^{+0.57}_{-0.58}$ & $8.18^{+0.94}_{-0.93}$ \\
$\gamma_{\mathrm{Be}}$ [km\,s$^{-1}$]\tablefootmark{b} & --          & $-0.5^{+2.7}_{-2.5}$ \\
$f(M)$ [$M_\odot$]                       & $0.716^{+0.088}_{-0.100}$   & $0.73^{+0.15}_{-0.17}$ \\
$\sigma_{\mathrm{WR}}$ [km\,s$^{-1}$]\tablefootmark{c} & $2.50^{+0.66}_{-0.37}$ & $3.22^{+0.85}_{-0.91}$ \\
$\sigma_{\mathrm{Be}}$ [km\,s$^{-1}$]\tablefootmark{c} & --          & $6.3^{+3.0}_{-3.6}$ \\
\hline
\multicolumn{3}{l}{\textit{Masses and orbit size}} \\
$M_{\mathrm{WR}}$ [$M_\odot$]            & --          & $8.8^{+2.0}_{-2.1}$ \\
$M_{\mathrm{Be}}$ [$M_\odot$]            & --          & $8.4^{+1.4}_{-1.6}$ \\
$M_{\mathrm{tot}}$ [$M_\odot$]           & --          & $17.2^{+3.3}_{-3.4}$ \\
$q = M_{\mathrm{Be}}/M_{\mathrm{WR}}$    & --          & $0.95^{+0.15}_{-0.14}$ \\
$a$ [au]                                 & --          & $4.77^{+0.22}_{-0.37}$ \\
$a$ [mas]                                & --          & $2.46^{+0.13}_{-0.20}$ \\
$a_0$ [mas]\tablefootmark{d}             & $0.696^{+0.008}_{-0.017}$   & $0.692^{+0.011}_{-0.013}$ \\
$\beta_G$\tablefootmark{d}               & --          & $0.204^{+0.039}_{-0.034}$ \\
\hline
\multicolumn{3}{l}{\textit{Astrometry}} \\
$\varpi$ [mas]\tablefootmark{e}          & $0.524^{+0.005}_{-0.015}$   & $0.519^{+0.011}_{-0.010}$ \\
$d$ [pc]                                 & $1909^{+53}_{-22}$          & $1928^{+37}_{-40}$ \\
$\mu_{\alpha^*}$ [mas\,yr$^{-1}$]        & $-2.8406^{+0.0048}_{-0.0044}$ & $-2.8397^{+0.0050}_{-0.0046}$ \\
$\mu_{\delta}$ [mas\,yr$^{-1}$]          & $-4.9648^{+0.0056}_{-0.0047}$ & $-4.9650^{+0.0052}_{-0.0054}$ \\
$\sigma_{\mathrm{AL}}$ [mas]\tablefootmark{c} & $0.111^{+0.005}_{-0.004}$ & $0.111^{+0.005}_{-0.004}$ \\
\hline
\end{tabular}
\tablefoot{The SB1 fit uses the WR RVs only; the SB2 fit also uses the RVs of the Be star. Values are posterior modes with 68\% highest-density intervals, derived quantities were computed for each posterior sample. $\omega_{\mathrm{WR}}$ is the argument of periastron of the WR star. \tablefoottext{a}{Periastron passage within both the \textit{Gaia} and RV time spans.} \tablefoottext{b}{Each RV data set has its own systemic velocity, which absorbs the zero point of its template.} \tablefoottext{c}{Jitter added in quadrature to the measurement errors; the astrometric jitter $\sigma_{\mathrm{AL}}$ is per CCD observation.} \tablefoottext{d}{Semi-major axis of the photocenter orbit, $a_0 = |B - \beta_G|\,a$, with $B = M_{\mathrm{Be}}/M_{\mathrm{tot}}$ and $\beta_G$ the fraction of the $G$-band flux from the Be star.} \tablefoottext{e}{Corrected for a parallax zero point of $-0.0507$\,mas, marginalized in the fit.}}
\end{table}

\section{Spectroscopic analysis}
\label{sec:specfit}

\begin{figure*}[thb]
    \centering
    \includegraphics[width=\textwidth]{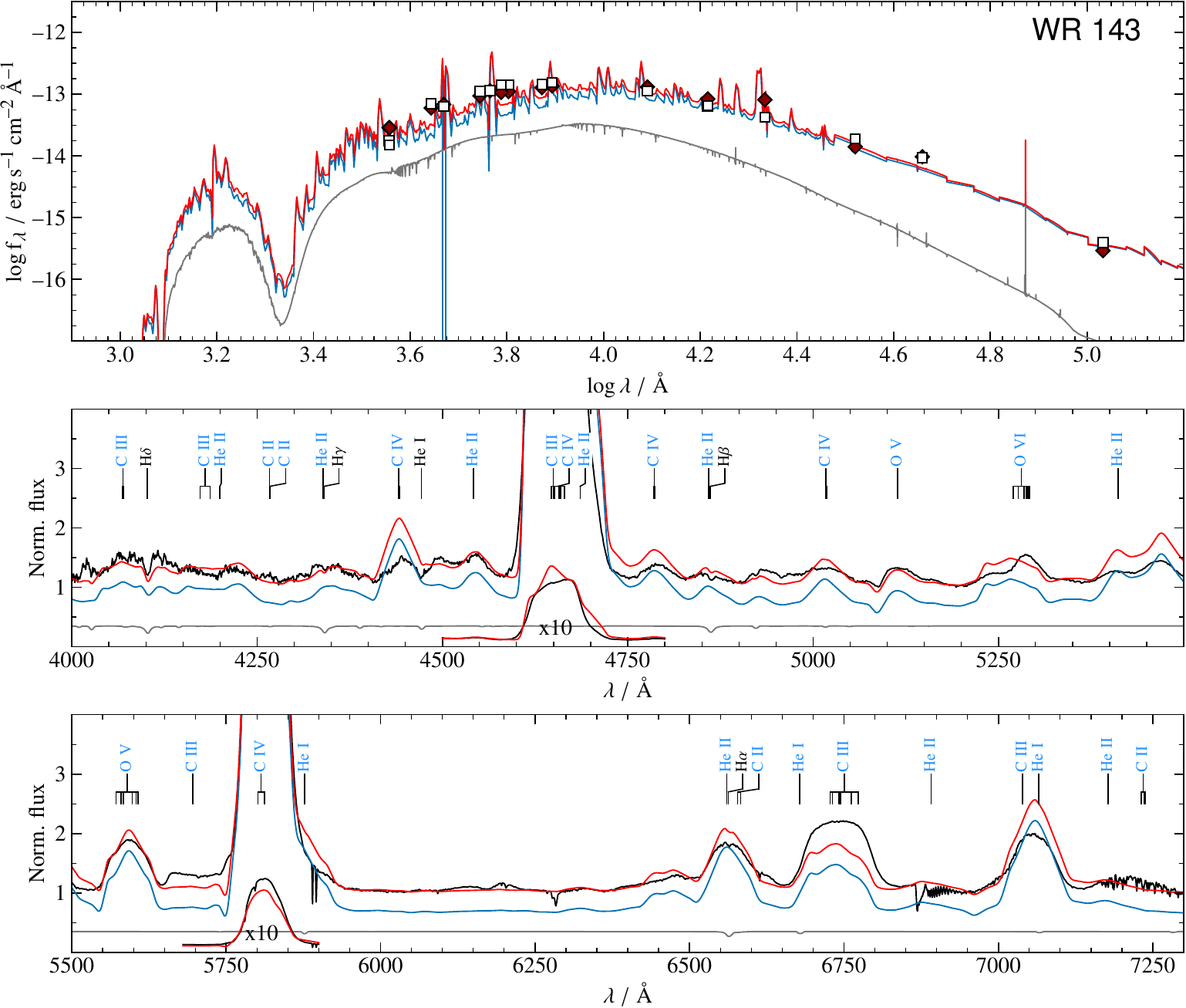}
    \caption{\textit{Top panel:} Spectral energy distribution of WR~143. The observed photometry (open squares) is compared to the combined reddened PoWR model (solid red line). The individual synthetic SEDs of the WR and Be star are shown as solid blue and gray lines, respectively. To account for the strong emission-line spectrum of the WC star, synthetic photometry was computed by convolving the model SED with the transmission function of each photometric passband. These synthetic photometric points, shown as dark red diamonds, reproduce the observed flux distribution from the near-ultraviolet to the mid-infrared. \textit{Middle and bottom panel:} Co-added optical spectra in which the Be star emission features are absent (black line) compared to the combined (red) and individual PoWR models of the WR (blue) and Be star (gray) companion. Prominent lines associated with a WC4 star are indicated by blue identification marks, while those associated with the Be star are marked by black identification marks.}
    \label{fig:spec_fit}
\end{figure*}

WR\,143 has not previously been subjected to a detailed stellar atmosphere analysis that accounts for its binary nature. \citet{2012Sander} performed a preliminary spectral fit under the assumption that the WR star is single, but did not report the resulting stellar parameters. From their figure~6, we infer that their best-fitting model has a stellar temperature of $T_\ast=\SI{100}{kK}$ and a transformed radius of $\log R_\mathrm{t}=0.3$. However, no other stellar parameters were provided. We therefore revisited spectroscopic analysis of WR~143, as described below.

\subsection{Modeling setup}

We performed a detailed stellar atmosphere analysis of both components of WR\,143  using the Potsdam Wolf-Rayet (PoWR) code, which computes expanding, non-local thermodynamic equilibrium (non-LTE) stellar atmospheres and is suitable for modeling both WR and OB-type stars \citep[e.g.,][]{2002Graefener,2003Hamann,2004Hamann,2012Sander,2015Sander}. To obtain initial estimates of the stellar parameters of the WR and Be star component, we employed the publicly available PoWR model grids\footnote{https://www.astro.physik.uni-potsdam.de/PoWR} for WC stars \citep{2012Sander} and OB-type stars \citep{2026Pauli}. These models were then tailored to fit the observed stellar spectra. For details on the modeling assumptions, we refer to the corresponding papers.

For the WR component, we assume that it is slowly rotating which cannot be seen in the broad emission line features. Therefore we did not convolve the synthetic WR spectrum by a rotation profile. For the Be star, however, rotation is expected to have a large impact on the derived stellar parameters. We inspected our HERMES spectra to identify epochs in which the absorption lines of the Be companion, particularly the Balmer and a few isolated He\,{\sc i} lines, are least affected by emission from its decretion disc. From these lines, we estimate a tentative projected rotational velocity of $v\sin i\approx\SI{240}{km\,s^{-1}}$. However, the broad and relatively weak absorption features are difficult to distinguish from the spectral noise, preventing a more reliable determination. Since the RV variations of both components are small compared to their intrinsic line widths, we co-added the individual spectra to improve the S/N for the subsequent spectral analysis.

\subsection{Optical flux ratios}

From the {\it Gaia} + SB2 fit described in Sect.\,\ref{sec:orbit}, we obtained a flux contribution of the Be star in the {\it Gaia} $G$-band of $\beta_G=0.20^{+0.04}_{-0.03}$. We used this information to construct the luminosity ratio of the WR and Be components during the stellar atmosphere fitting. We note that the WR star with its strong emission lines contributes a significant fraction of the light in the $G$-band. By convolving the synthetic model spectra with the {\it Gaia} $G$-band filter function, we find that the normalized optical WR spectrum needs to scaled to $\approx67\%$ and the normalized optical OB-star spectrum to $\approx33\%$ in order to be consistent with the flux-ratio in the {\it Gaia} $G$-band. 

\subsection{Stellar parameters of the Be star}

We explored a broad range of stellar temperatures and surface gravities for the Be star. However, the strong rotational broadening and the limited number of suitable diagnostic lines prevent a precise determination of its atmospheric parameters. We adopted the model ``25-38'' from the OB-star grid of \citet{2026Pauli}, although neighboring models provide comparably good fits. The range of acceptable models corresponds to $T_{\ast,\,\mathrm{Be}}=\SI{25\pm7}{kK}$ and $\log(g_\mathrm{Be}/(\si{cm\,s^{-2}}))=3.6\pm0.6$. 

\subsection{Stellar and wind parameters of the WC star}

For the WC component, we followed the fitting procedure described by \citet{2012Sander}. Starting from the publicly available WC model grid, we used the line ratios of the different carbon lines and their intensities to constrain the stellar temperature and transformed radius to $T_{\ast,\,\mathrm{WC}}=100^{+12}_{-10}\,\mathrm{kK}$ and $\log R_\mathrm{t}=0.3\pm0.1$, respectively. The PoWR grid models assume a constant terminal wind velocity $\varv_{\infty,\,\mathrm{grid}}=\SI{2000}{km\,s^{-1}}$. However, this yields to systematically too narrow emission lines when compared to observations. From our measurements of the C\,{\sc iv}\,$\lambda5808$, the He\,{\sc ii}\,$\lambda6560$, and the C\,{\sc iii}\,$\lambda6750$ lines, the terminal velocity is about $\varv_\infty=\SI{2500\pm150}{km\,s^{-1}}$.

Additionally, the models with the standard grid abundances do not simultaneously reproduce the observed strengths of the carbon, oxygen, and helium emission lines for WR~143. Similar discrepancies were reported by \citet{2012Sander} for other Galactic WC4 stars. They adopted enhanced carbon and oxygen mass fractions of $X_\mathrm{C}=0.5$ and $X_\mathrm{O}=0.15$, corresponding to a helium mass fraction of $Y=0.35$. Therefore, we calculated a small grid within the identified parameter space with updated abundances. Indeed, we confirm that the updated model with enhanced carbon and oxygen and $T_{\ast,\,\mathrm{WC}}=100^{+12}_{-10}\,\mathrm{kK}$ and $\log R_\mathrm{t}=0.3\pm0.1$ reproduces the observed spectrum the best (see Fig.~\ref{fig:spec_fit}).

\subsection{Luminosity and mass estimates}

To determine the stellar luminosities, we fit the observed spectral energy distribution (SED) with the combined fluxes of the two stellar atmosphere models adopted for the optical spectral analysis. The fitting of the optical spectra and the SED is a combined and iterative approach and is done fully consistently. Since WR\,143 is subject to substantial interstellar extinction, the inferred luminosities are primarily constrained by the reddening correction and are comparatively insensitive to the exact choice of stellar atmosphere models, at least within the stated error margins.

We account for interstellar extinction using the reddening law of \citet{1989Cardelli}. The observed SED is best reproduced with a color excess of $E_{B-V}=\SI{1.55\pm0.05}{mag}$ and a total-to-selective extinction ratio of $R_V=2.9\pm0.05$. The resulting fit is shown in the upper panel of Fig.~\ref{fig:spec_fit}. We derive a combined luminosity of $\log(L/L_\odot)=5.32\pm0.2$, with individual luminosities of $\log(L_\mathrm{WC}/L_\odot)=5.3\pm0.2$ and $\log(L_\mathrm{Be}/L_\odot)=4.1\pm0.2$ for the WC and Be components, respectively. The uncertainties are dominated by the reddening correction, while those associated with the distance and the adopted stellar atmosphere models have a smaller impact.

We estimate the current mass of the WR component using the mass-luminosity relation of \citet{1989Langer}. For WC stars, the inferred mass depends primarily on the stellar luminosity, with a weaker dependence on the surface helium abundance. Accounting for both the luminosity uncertainty and the helium abundances, we obtain a current mass of $M_{\mathrm{WR}}=11.4^{+3.4}_{-2.5}\,M_\odot$. This is somewhat higher than the orbital mass obtained from the {\it Gaia} + SB2 fit, but agrees within the error margins.

For the Be companion, the large uncertainty in the surface gravity prevents a reliable spectroscopic mass determination. Furthermore, the uncertainties in its atmospheric parameters do not allow us to constrain its evolutionary mass sufficiently well. In the following section, we therefore investigate possible masses of the Be star based on the derived orbital parameters.

\section{Discussion}
\label{sec:dis}

\subsection{Component masses}
\label{sec:dis_masses}

From the {\it Gaia} + SB2 fit described in Sect.\,\ref{sec:orbit}, we obtain component masses of $M_{\rm WR}=8.8^{+2.0}_{-2.1}\,M_\odot$ and $M_{\rm Be}=8.4^{+1.4}_{-1.6}\,M_\odot$. While these measurements are essentially dynamical and are derived from Kepler's laws, they are still contingent upon the accuracy of RV measurements of the two components. In particular, the Be RVs rely on a small number of spectral lines that are also broad and diluted by the WR. 

\begin{figure}
    \centering
    \includegraphics[width=\columnwidth]{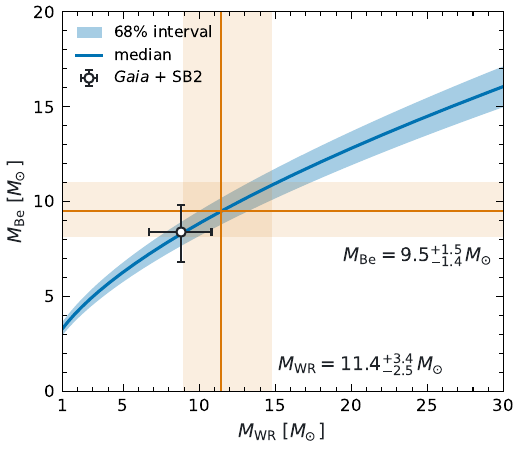}
    \caption{Combined constraints on $M_{\rm WR}$ and $M_{\rm Be}$ from the spectroscopic mass function and inclination. The blue line tracks $M_{\rm Be}$ as a function of $M_{\rm WR}$, with 68\% confidence interval shown as the shaded region. The SED-based $M_{\rm WR}$ estimate and corresponding $M_{\rm Be}$ are shown in orange lines, with 68\% confidence intervals as shaded regions. The best-fit {\it Gaia} + SB2 point is also shown for reference.}
    \label{fig:masses}
\end{figure}

As an alternate approach, we used the spectroscopic mass function from the SB1 fit and the luminosity-based WR mass to derive plausible masses for the secondary. We drew 20\,000 Monte Carlo samples of the SB1 mass function, $f(M) = 0.716^{+0.088}_{-0.100}\, M_\odot$, and the orbital inclination, $i = {134.2^{+1.8}_{-1.3}}^\circ$. For each sample we solved the mass function, $f(M) = (M_{\rm Be}\,{\rm sin}\, i)^3 / (M_{\rm WR} + M_{\rm Be})^2$, for $M_{\rm Be}$ over a grid of WR masses $M_{\rm WR} = 1-30\,M_\odot$. For any fixed $M_{\rm WR}$, this cubic in $M_{\rm Be}$ has a single positive root. At each $M_{\rm WR}$, the median and the 16th–84th percentiles of the resulting $M_{\rm Be}$values define the median relation and its 68\% bands, as shown in Fig.~\ref{fig:masses}. The luminosity-based WR mass $M_{\mathrm{WR}}=11.4^{+3.4}_{-2.5}\,M_\odot$ yields a companion mass of $M_{\mathrm{Be}}=9.5^{+1.5}_{-1.4}\,M_\odot$.

The WR luminosity-based + SB1 masses are systematically higher than the {\it Gaia} + SB2 masses, although consistent within $1\sigma$. Higher S/N observations to better measure RVs for the Be component will be instrumental in refining dynamical mass measurements for WR~143.

\subsection{Possible evolutionary scenarios}
\label{sec:wr143-history}
    Forming WR stars at solar metallicity has two main competing channels: i) self-stripping via stellar winds, or ii) losing the envelope during a binary interaction. Below we discuss the feasibility of both channels in explaining the observed stellar and orbital parameters.

\subsubsection{Classical binary evolution}
\label{sec:dis_evo}

    To investigate if the systems can be observed via binary interactions, we employed the large detailed grid of binary evolution models from \citet{2026Jin}. The grid encompasses 38\,430 Galactic binary evolution models, which we searched for systems that reproduce the properties of WR~143 at a common age. To identify candidate models, we selected detached systems containing a hydrogen-depleted, carbon-enriched primary ($X_{\rm H}<10^{-3}$, $X_{\rm C}>0.01$, and $X_{\rm C}>X_{\rm N}$ at the surface). We required the orbital period, the WR and OB companion masses from the SB2 solution, and luminosities to fall within their respective $1\sigma$ intervals. Given the well-known discrepancy between observed and predicted temperatures of WR stars \citep{2007Crowther,2006Hamann} and the large uncertainty in the temperature estimate of the companion, we disregarded effective temperatures in the search for possible models.

    \begin{table*}[tbp]
        \centering
        \caption{Representative Galactic binary models for WR~143.}
        \label{tab:wr143_evo}
        \begin{tabular}{lrrrrrrrrr}
        \hline
        Model & $M_{\rm 1,ini}$ & $M_{\rm 2,ini}$ & $q_{\rm ini}$ & $P_{\rm ini}$ & $P$ & $M_{\rm WC}$ &$\log L_{\rm WC}$ & $M_{\rm OB}$ & $\log L_{\rm OB}$\\
        & [$M_\odot$] & [$M_\odot$] & & [d]& [d] & [$M_\odot$] & [$L_\odot$] & [$M_\odot$] & [$L_\odot$]\\
        \hline
        A &39.81&9.95&0.25&1000&886.9&9.22&5.276&10.24&3.795\\
        B &35.48&10.64&0.30&1000&886.9&8.96&5.236&10.95&3.903\\
        C &31.62&9.49&0.30&1259&886.8&7.72&5.133&9.73&3.731\\
        D &44.67&6.70&0.15&1259&887.1&10.43&5.361&6.92&3.198\\
        \hline
        \end{tabular}
    \end{table*}

    Fourteen tracks satisfy our selection criteria. Their initial primary and secondary masses span $28$\,--\,$45\,M_\odot$ and $10.6$\,--\,$13.9\,M_\odot$, respectively, with initial mass ratios $q_{\rm ini}=M_{\rm 2,ini}/M_{\rm 1,ini}=0.25$\,--\,$0.40$ and periods of $500$\,--\,$1120$\,d. A summary of the four best fitting models is provided in Table~\ref{tab:wr143_evo}. All systems undergo Case~B mass transfer. When matching the luminosity of the OB star, the predicted companion masses are around $10.95$--$14.29\,M_\odot$ and exceed the upper $1\sigma$ limit of the OB star companion (e.g., see model B in  Table~\ref{tab:wr143_evo}). Conversely, the two tracks that reproduce both dynamical masses, the WC luminosity, and the orbital period yield $\log(L_{\rm Be}/L_\odot)\leq3.8$ (e.g., see models A, C, and D in Table~\ref{tab:wr143_evo}), compared to the measured $4.10\pm0.20$. 
    
    This discrepancy might hint at at the mass-discrepancy problem, or missing physics in the accretion process. However, given that also the luminosity-based mass estimate of the WR star overestimated the orbital mass, it might indicate as well that the distance to the object might be slightly overestimated, leading to a systematic shift in the derived luminosities, and thus the associated masses. When adopting a higher mass for the WC star, the mass function would allow for OB-star companions as massive as $11\,M_\odot$ (see Sect.~\ref{sec:dis_masses}). When considering this, we find that model B in Table~\ref{tab:wr143_evo} explains the observed parameters the best. Hence we focus here on the discussion of this model. 

    \begin{figure}[tbp]
        \centering
        \includegraphics[width=\columnwidth]{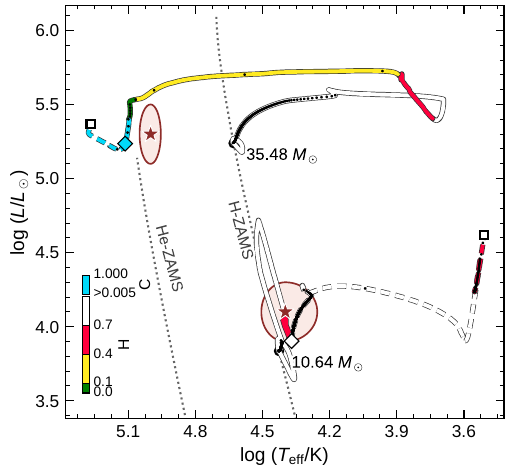}
        \caption{Hertzsprung-Russel diagram showing the evolutionary tracks of model~B compared to the observed positions of the WC and OB star. Solid curves connect the initial models to the currently observed orbital configuration of WR~143 (diamonds). Dashed curves show the future evolution of the binary system. Black dots on the evolutionary tracks mark intervals of $30\,000$\,yr while colors indicate surface hydrogen mass fraction, with cyan taking precedence for $X_{\rm C}>0.005$. Dotted lines show the hydrogen and helium zero age main-sequence (ZAMS). Red stars indicate the observed positions of the WC and OB star. Shaded outlines illustrate marginal $1\sigma$ error ellipses.}
        \label{fig:wr143-tracks}
    \end{figure}
    
    Fig.~\ref{fig:wr143-tracks} shows the evolutionary tracks of model~B. Here the stars start with primary and secondary masses of $35.5$ and $10.6\,M_\odot$, respectively, and an orbital period of $1000$\,d. After core-hydrogen exhaustion, the primary initiates mass transfer, spinning up the secondary to near-critical rotation. At an age of $5.79$\,Myr, the model contains an $8.96\,M_\odot$ WC star with $\log(L_{\rm WC}/L_\odot)=5.24$ and a $10.95\,M_\odot$ companion with $\log(L_{\rm Be}/L_\odot)=3.90$. The predicted WC surface mass fractions of helium, carbon, and oxygen are 0.29, 0.54, and 0.15, respectively. Even though we did not include these abundances in the fitting procedure, they are surprisingly close to those found during the spectral analysis.
    
    While the binary evolution models can reproduce most of the observed features, they are limited to the model assumptions, which might prevent a better agreement. For instance, the adopted rotationally limited accretion prescription yields a net accretion efficiency of only about $3\%$. More efficient accretion could allow an initially less massive secondary to reach the observed luminosity, although the survival of such systems depends on the stability of mass transfer at low $q_{\rm ini}$. Furthermore, mixing and rejuvenation also affect the luminosity of the mass gainer and might yield a better agreement. However, varying these parameters requires the calculation of large model grids and is beyond the scope of this comparison.
    
    The rotation rate of the secondary is also of particular interest given the Be nature of the companion. Despite its small mass gain, the secondary in model~B rotates at $557\,\mathrm{km\,s^{-1}}$. Assuming that the Be companion's rotation axis is aligned with the orbit, the estimated $v\sin i=240\,\mathrm{km\,s^{-1}}$ and $i_{\rm orb}=134.3^\circ$ imply an equatorial velocity of $335\,\mathrm{km\,s^{-1}}$. The discrepancy could reflect more efficient angular momentum loss by the accretor. However, the observed rotation rate of the Be star is poorly constrained (see Sect.\,\ref{sec:specfit}), and higher S/N observations enabling stronger constraints will be crucial.

\subsubsection{Effective single-star evolution}
\label{sec:dis_evo_single}
    Eddington-limit-induced mass ejections, such as those occurring during a luminous blue variable (LBV) phase, may allow the primary to shed its hydrogen-rich envelope without filling its Roche lobe \citep{2026Pauli}. We calculated a small single-star grid using the model setup of \citet{2026Pauli} at solar metallicity to investigate this channel. Using this grid we assume coeval single-star models and reconstructed circular orbits assuming isotropic, adiabatic mass loss and negligible wind accretion to approximate the effects of binary evolution, without needing to calculate several thousands of binary evolution models.
    
    We find that primaries with initial masses of $50$\,--\,$56\,M_\odot$ can reach the observed WR mass and luminosity. Due to the large mass loss during the eruptive mass-loss episodes, for initial component masses of $56.2$ and $11.2\,M_\odot$, the observed period of WR~143 implies an initial period of about 88\,d. With this orbital configuration we calculated that the primary fills at most $30\%$ of its Roche lobe. At $4.74$\,Myr, it has a mass of $10.0\,M_\odot$ and $\log(L/L_\odot)=5.3$, while its companion has $\log(L/L_\odot)=3.91$ and $T_{\rm eff}=25.8$\,kK, although its mass still exceeds the dynamical estimate by nearly $2\sigma$.

    Given the large orbital period and the fast winds of hot massive stars, including LBVs, we do not expect that the secondary can accrete material from the stellar wind. The single star models we calculated all have an initial rotational velocity of $100\,\mathrm{km\,s^{-1}}$, meaning that without accretion the secondary is rotating too slowly. 
    %It might be that the secondary was born with a higher rotational period which might explain the current projected rotational velocity, but this would make it hard to explain why the secondary sometimes shows Be emission features. 
    Additionally, at the selected epoch, the detached model for the primary has surface helium, carbon, and oxygen mass fractions of 0.09, 0.46, and 0.43, respectively. The oxygen abundance is much higher than the one derived from our spectroscopic analysis. While the eruptive mass loss provides an alternative channel for forming wide-period WR systems, especially for WO stars, it seems unlikely to be the case for WR~143.

\subsection{The nature of the non-circular orbit}
\label{sec:wr143-ecc}

Long-period early-type binaries exhibit a broad distribution of eccentricities \citep{2017Moe}. WR~143 may therefore have formed in an eccentric orbit. The question is whether its measured eccentricity of $0.253^{+0.022}_{-0.028}$ could have survived both tidal dissipation as the primary expanded and potentially the subsequent exchange of mass and angular momentum.

In the binary models discussed in Sect.~\ref{sec:dis_evo}, it is assumed that the stars are born in circular orbits. However, we know that in our preferred model B (see Sect.~\ref{sec:dis_evo}), the primary transfers $11.4\,M_\odot$ in approximately $6300$\,yr, counting epochs with $\dot M_{\rm trans}>10^{-6}\,M_\odot\,\mathrm{yr^{-1}}$. The secondary gains only $0.33\,M_\odot$ of the transferred mass. The model assumes that the rejected material carries the specific orbital angular momentum of the accretor. During this episode the period decreases from 1306 to 415\,d. The primary subsequently loses another $9.2\,M_\odot$ through winds. For isotropic, adiabatic mass loss with negligible accretion, wind mass loss thus accounts for the widening to the currently observed period. Under these assumptions the secular eccentricity remains constant, so the system would already have had to be appreciably eccentric at detachment.

Phase-dependent mass transfer can either excite or damp eccentricity \citep{2009Sepinsky,2026Parkosidis}. In the point-mass limit of fully non-conservative isotropic re-emission, \citet{2026Parkosidis} find damping for donor-to-accretor mass ratios above 1.28. This ratio (defined inversely to our initial mass ratio) decreases from 2.79 to 1.66 during transfer in our model~B. As a limiting estimate, we applied the corresponding angular momentum balance to the circular model's mass history, adopting a constant retention efficiency of $0.029$ and neglecting tides. For $p=a(1-e^2)$ we obtain $p_{\rm det}/p_{\rm onset}\simeq0.45$. If all transfer occurs impulsively at periastron and the point of transfer remains periastron until circularization, $p/(1+e)$ is conserved. Retaining $e_{\rm det}=0.253$ would then require $e_{\rm onset}\simeq1.253/0.45-1\simeq1.8$, which is impossible for a bound binary.

Thus, even the short Case B mass transfer phase occurring in model~B could erase the eccentricity in the periastron-only limit. Transfer distributed over a larger fraction of the orbit may allow residual eccentricity. However, our circular tracks cannot determine its magnitude or the contribution of tides. 

In the detached single star scenario (see Sect.~\ref{sec:dis_evo_single}), adopting the measured eccentricity throughout and scaling the Roche radius with the instantaneous separation gives a maximum periastron filling factor of only $0.30/(1-e)\simeq0.40$. This makes preservation of a primordial eccentricity more plausible, although rapid or asymmetric eruptions could themselves alter the orbit \citep{2026Xu}.

\subsection{Implications for the formation of OB + BH binaries}\label{sec:wr143-bh}

WR binaries are predicted to cover a large period range \citep{2022Pauli,2026Briel}, which has large implications on the predicted OB + BH populations \citep{2020Langer}.  At LMC metallicity, \citet{2020Langer} predict a broad peak near 100\,d for OB + BH binaries formed through Case~B mass transfer, with periods extending to about 1000\,d. At the last saved epoch of primary evolution in our preferred binary model~B, the component masses are $M_{\rm WR}=7.98\,M_\odot$ and $M_{\rm Be}=10.94\,M_\odot$, and the period is 982\,d. If the WR star forms a black hole (BH) with little further mass loss and a negligible natal kick, WR~143 could therefore produce a Be + BH binary near the long-period end of this distribution. Such systems may be difficult to identify owing to their long periods, broad stellar absorption lines, and potentially weak X-ray emission. The latest catalog of confirmed BH + luminous companions from {\it Gaia} DR4 does not include any binary hosting a massive star \citep{GaiaCollaboration2026bh}, although some candidates were reported by \citet{2026Janssens} that remain to be confirmed.

Particularly noteworthy here is the non-zero eccentricity of WR~143. In the literature, it is heavily discussed if upon formation of a BH the system experiences a weak natal kick \citep[e.g.][]{2024Vigna}. If, in case like for WR~143, the orbit remains eccentric until collapse, a wide OB + BH binary could inherit a substantial eccentricity even in the absence of a kick, biasing our interpretation of OB + BH systems and their supernova history. For example, for an initially circular orbit, instantaneous symmetric mass loss without a kick gives $e_{\rm post}=\Delta M/(M_{\rm BH}+M_{\rm Be})$. For an $8\,M_\odot$ BH and an $11\,M_\odot$ Be star with $e_{\rm post}=0.253$, this would imply an ejected mass of $4.8\,M_\odot$. The same eccentricity could instead survive a collapse with negligible mass loss. Inferences of natal kicks in wide systems should therefore allow for a distribution of pre-collapse eccentricities and, where possible, incorporate independent constraints from the systemic velocity \citep{2025Willcox}.

\section{Conclusion}
\label{sec:conclusion}

We present a combined spectroscopic and astrometric orbital solution for WR~143 based on epoch astrometry from {\it Gaia} DR4 and multi-epoch spectroscopic observations from Mercator/HERMES. It marks an important addition to the catalog of well-characterized long-period WR binaries. Using RV measurements for both components, we report dynamical mass estimates for the binary components $M_{\rm WR} = 8.8^{+2.0}_{-2.1}\,M_\odot$ and $M_{\rm Be} = 8.4^{+1.4}_{-1.6}\,M_\odot$. Given the RVs of the Be component are based on spectral lines that are broad, few in number, and have low S/N, we also derived masses based on the WR luminosity and the SB1 fit, yielding slightly higher but consistent component masses $M_{\rm WR} = 11.4^{+3.4}_{-2.5}\,M_\odot$ and $M_{\rm Be} = 9.5^{+1.5}_{-1.4}\,M_\odot$.

We also performed a spectroscopic analysis for the binary components accompanied by comparison with detailed single and binary evolution models. Formation via a Case B mass transfer episode is preferred, especially owing to the rapid rotation of the Be companion which is difficult to explain without any mass accretion. The eccentric orbit of WR~143 makes it an excellent benchmark system to explore eccentric mass transfer, and adds an important reminder that post-interaction progenitors of OB + BH binaries do not need to be circular.

\begin{acknowledgements}
This research has used measurements obtained at the Mercator Observatory which receives funding from the Research Foundation - Flanders (FWO) (grant agreement I000325N and I000521N). This research received support from Long term structural funding - Methusalem funding by the Flemish Government (project SOUL, METH/24/012) at KU Leuven. DP acknowledges financial support from the Research Foundation Flanders (FWO) under grant agreement No. 1256225N. TS acknowledges support from the Israel Science Foundation (ISF) under grant number 0603225041 and from the European Research Council (ERC) under the European Union’s Horizon 2020 research and innovation program (grant agreement 101164755/METAL).

\end{acknowledgements}

\bibliographystyle{aa} % style aa.bst
\bibliography{aanda} % your references WR.bib

\begin{appendix}

\counterwithin{figure}{section}

\onecolumn

\section{Summary of HERMES observations}
\label{app:obs}

\begin{table*}[ht!]
\centering
\caption{Relative radial velocities of WR\,143. Columns 1--4 list the individual spectra: the SB1 cross-correlation RV of the WR component and the S/N measured in the line-free region 5330--5380\,\AA. Columns 5--9 list the 30-day binned values for the WR and Be components. $\langle{\rm BJD}\rangle$ is the mean epoch of each bin. The template observation and its bin are shown in bold. Bins without a Be measurement are marked with ``--''.}
\label{tab:wr143_rvs}
\begin{tabular}{cccc|ccccc}
\hline\hline
\multicolumn{4}{c|}{Individual spectra} & \multicolumn{5}{c}{30-day bins} \\
\cline{1-4}\cline{5-9}
BJD $-$ 2450000 & RV$_{\rm WR}$ & $\sigma_{\rm RV}$ & S/N &
$\langle$BJD$\rangle$ $-$ 2450000 & RV$_{\rm WR}$ & $\sigma_{\rm WR}$ & RV$_{\rm Be}$ & $\sigma_{\rm Be}$ \\
{[d]} & [km\,s$^{-1}$] & [km\,s$^{-1}$] & & [d] & [km\,s$^{-1}$] & [km\,s$^{-1}$] & [km\,s$^{-1}$] & [km\,s$^{-1}$] \\
\hline
8189.7457 & $-3.63$ & 1.54 & 29 & 8189.7457 & $-3.95$ & 1.54 & $3.5$ & 10.3 \\[3pt]
8268.6563 & $1.99$ & 1.54 & 25 & 8268.6563 & $1.68$ & 1.54 & $-2.0$ & 8.1 \\[3pt]
8723.5075 & $2.51$ & 1.54 & 22 & \multirow{2}{*}{8725.4076} & \multirow{2}{*}{$3.41$} & \multirow{2}{*}{1.54} & \multirow{2}{*}{$-2.3$} & \multirow{2}{*}{9.7} \\
8727.5533 & $5.21$ & 1.55 & 23 & & & & & \\[3pt]
8759.5106 & $-1.76$ & 1.56 & 24 & \multirow{2}{*}{8767.0141} & \multirow{2}{*}{$-2.67$} & \multirow{2}{*}{1.55} & \multirow{2}{*}{$9.8$} & \multirow{2}{*}{8.9} \\
8775.3291 & $-2.93$ & 1.55 & 23 & & & & & \\[3pt]
8799.4596 & $5.67$ & 1.67 & 8 & 8799.4596 & $5.27$ & 1.67 & -- & -- \\[3pt]
9039.6887 & $-4.86$ & 1.57 & 12 & \multirow{2}{*}{9051.3722} & \multirow{2}{*}{$-8.61$} & \multirow{2}{*}{1.54} & \multirow{2}{*}{$35.9$} & \multirow{2}{*}{8.6} \\
9056.6398 & $-9.84$ & 1.55 & 18 & & & & & \\[3pt]
9091.4917 & $-3.63$ & 1.57 & 14 & \multirow{5}{*}{9106.0757} & \multirow{5}{*}{$-4.45$} & \multirow{5}{*}{1.54} & \multirow{5}{*}{$4.3$} & \multirow{5}{*}{5.7} \\
9101.4761 & $-1.94$ & 1.55 & 19 & & & & & \\
9106.5476 & $-6.22$ & 1.57 & 15 & & & & & \\
9111.5265 & $-3.86$ & 1.56 & 20 & & & & & \\
9112.5172 & $-5.50$ & 1.56 & 19 & & & & & \\[3pt]
9148.3351 & $2.86$ & 1.58 & 11 & \multirow{2}{*}{9149.5684} & \multirow{2}{*}{$1.64$} & \multirow{2}{*}{1.55} & \multirow{2}{*}{--} & \multirow{2}{*}{--} \\
9150.3774 & $1.42$ & 1.56 & 15 & & & & & \\[3pt]
9206.3313 & $13.20$ & 1.57 & 13 & 9206.3313 & $12.89$ & 1.57 & -- & -- \\[3pt]
9344.6588 & $38.88$ & 1.56 & 14 & \multirow{2}{*}{9353.1931} & \multirow{2}{*}{$37.38$} & \multirow{2}{*}{1.55} & \multirow{2}{*}{$-12.3$} & \multirow{2}{*}{8.4} \\
9368.6158 & $35.58$ & 1.59 & 10 & & & & & \\[3pt]
9381.6463 & $29.83$ & 1.55 & 16 & \multirow{2}{*}{9389.4751} & \multirow{2}{*}{$29.73$} & \multirow{2}{*}{1.55} & \multirow{2}{*}{$-24.4$} & \multirow{2}{*}{9.5} \\
9397.6596 & $30.29$ & 1.56 & 15 & & & & & \\[3pt]
9719.6623 & $-1.69$ & 1.55 & 17 & 9719.6623 & $-2.00$ & 1.55 & $19.8$ & 5.5 \\[3pt]
9763.6331 & $-5.14$ & 1.55 & 19 & \multirow{2}{*}{9764.8123} & \multirow{2}{*}{$-6.06$} & \multirow{2}{*}{1.54} & \multirow{2}{*}{$16.6$} & \multirow{2}{*}{7.7} \\
9766.5793 & $-6.55$ & 1.55 & 17 & & & & & \\[3pt]
10153.6256 & $21.63$ & 1.55 & 19 & \multirow{3}{*}{10158.1083} & \multirow{3}{*}{$21.45$} & \multirow{3}{*}{1.54} & \multirow{3}{*}{$-10.9$} & \multirow{3}{*}{5.1} \\
10160.4777 & $21.33$ & 1.55 & 17 & & & & & \\
10161.4841 & $22.29$ & 1.55 & 19 & & & & & \\[3pt]
10453.6772 & $7.60$ & 1.54 & 43 & 10453.6772 & $7.29$ & 1.54 & $-14.8$ & 5.6 \\[3pt]
10512.5721 & $0.82$ & 1.54 & 41 & \multirow{2}{*}{\textbf{10518.1865}} & \multirow{2}{*}{$-0.01$} & \multirow{2}{*}{1.53} & \multirow{2}{*}{$0.0$} & \multirow{2}{*}{3.0} \\
\textbf{10522.5877} & $-0.03$ & 1.53 & 43 & & & & & \\
\hline
\end{tabular}
\end{table*}

\newpage
\section{Variable emission features in H$_\alpha$}
\label{app:halpha}

\begin{figure}[ht!]
    \centering
    \includegraphics[scale=1]{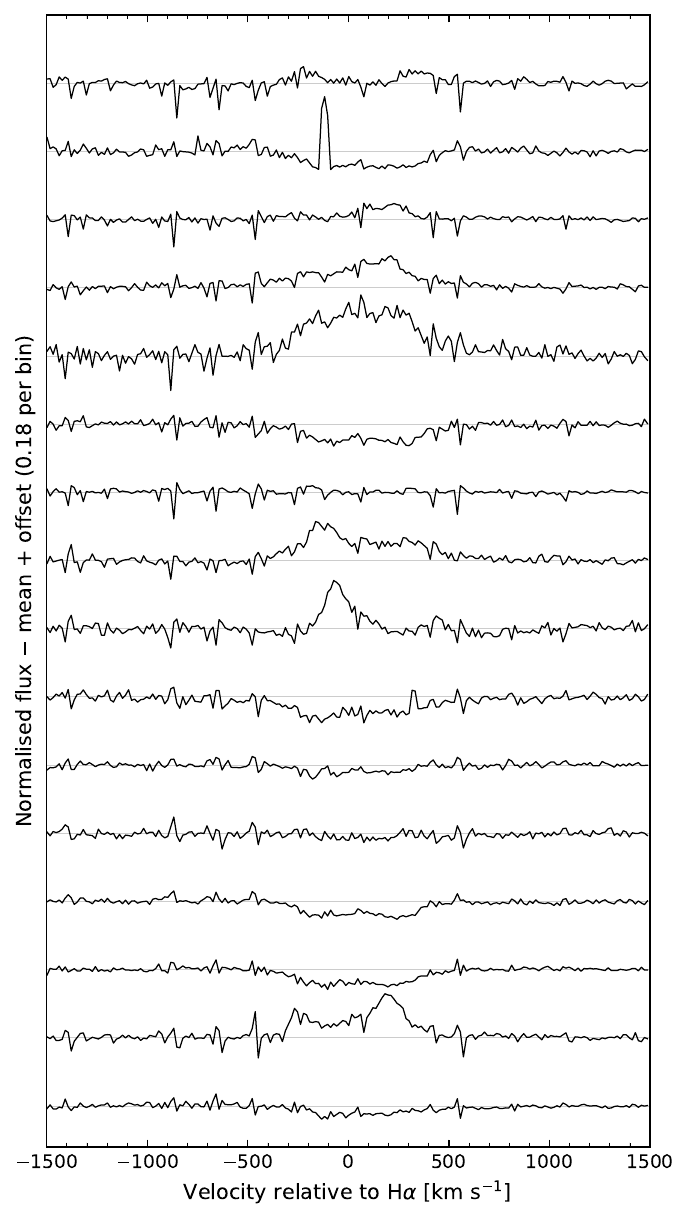}
    \caption{Time variability of the H$\alpha$ profile of WR 143. Each spectrum shows the difference between the mean of one time bin as described in Sect.\,\ref{sec:be} and the mean of all 30 HERMES spectra (2018--2024). Before subtraction, every spectrum was normalized by a quadratic polynomial fitted to the line wings at 1000 < |$v$| < 2000 km s$^{-1}$, and the residuals were binned to $\approx15$ km s$^{-1}$. Time runs from top to bottom. Successive spectra are offset by 0.18, and the grey horizontal lines mark zero for each. Velocities are relative to the H$\alpha$ rest wavelength. Narrow spikes are residuals of telluric lines.}
    \label{fig:halpha}
\end{figure}

\end{appendix}

\end{document}